\documentclass[twocolumn]{openjournal}
\usepackage{amsmath}
\usepackage{xurl}
\usepackage{booktabs}
\usepackage{orcidlink}
\usepackage{xcolor}
\usepackage{textgreek}
\usepackage{upgreek}
\usepackage[utf8]{inputenc}
\usepackage[english]{babel}
\usepackage{amsmath}
\usepackage{float}
\usepackage{subfigure}

\usepackage{hyperref}
\hypersetup{
    unicode,
    colorlinks=true,
    linkcolor=magenta,
    citecolor=blue,
    filecolor=linkcolor,
    urlcolor=magenta,
}
\usepackage{color,colortbl}
\definecolor{linkcolor}{rgb}{0.0,0.3,0.5}
\DeclareGraphicsExtensions{.bmp,.png,.jpg,.pdf}
\usepackage{verbatim}
\usepackage[normalem]{ulem}
\usepackage{orcidlink}
\usepackage{soul}
\begin{document}

\title{PB 6108: An intermediate polar at the upper edge of the period gap\\ with a magnetic gating burst and dwarf nova outbursts}
\author{Arti Joshi$^{\orcidlink{0000-0001-9275-0287}}$}
	\affiliation{Institute of Astrophysics, Pontificia Universidad Católica de Chile, Av. Vicuña MacKenna 4860, 7820436, Santiago, Chile}
\email{ajoshi@astro.puc.cl, aartijoshiphysics@gmail.com}

\begin{abstract}
This study presents a detailed analysis of the cataclysmic variable (CV) PB~6108, using optical photometry from the Transiting Exoplanet Survey Satellite (\textit {TESS}). Periods of $\sim 3.1$~h, $\sim$ $3524$~s, and $\sim$ $5140$~s are detected and can be interpreted as probable orbital, spin, and beat periods of the system, respectively. The detection of these periodicities provides evidence that the system belongs to the intermediate polar (IP) class of magnetic CVs. Based on these periods, PB~6108 lies just above the upper edge of the period gap (2--3 h) and has a high spin-to-orbital period ratio of $\sim$ 0.32, well above the 0.01--0.1 range seen in most confirmed IPs, making it a rare addition to this sparsely populated region of parameter space.  The \textit {TESS} light curve reveals a short-burst feature with a peak luminosity of $ \sim  1.4\times10^{32}$~erg~s$^{-1}$, a total energy of $ \sim  5.4\times10^{35}$~erg, and a duration of $ \sim 0.3$~d, which seems consistent with a magnetic gating burst, adding a new example to this class of phenomena. This \textit{TESS} burst occurred during an extended quiescent phase that lasted $\sim$ 16 yr. Following this quiescent interval, the long-term light curve reveals the onset of several dwarf nova outbursts. This transition may reflect a secular drift in the mass-transfer rate from the donor, likely driving the disc into the disc-instability-dominated regime.
\end{abstract}



\section{Introduction}
\label{sec:intro}
Cataclysmic Variables (CVs) are binary star systems in which a primary white dwarf (WD) accretes material from a secondary main-sequence star \citep{Warner95}. The magnetic field of the WD plays an important role in shaping the accretion process, based on which CVs are classified as non-magnetic and magnetic. Dwarf novae, a class of non-magnetic CVs, show outbursts caused by a thermal-viscous instability in the accretion disc, described by the disc instability model \citep[DIM;][]{Osaki74}, recurring on timescales ranging from a few weeks to tens of months. These outbursts typically exhibit amplitudes of 2--9~mag. In magnetic systems, the disc is generally truncated by the WD's magnetic field, making dwarf nova outbursts less likely to occur \citep{Hameury17}. Instead, two other kinds of events, with amplitudes and durations typically smaller than those of dwarf nova outbursts, are more commonly observed in these systems: micronovae and magnetic gating bursts. Micronovae are associated with localized thermonuclear runaways in a magnetically confined accretion column \citep{Scaringi22a}, while magnetic gating bursts arise from instabilities at the disc-magnetosphere boundary \citep{Dangelo10, Dangelo12, Scaringi17, Scaringi22b}.

\begin{table*}
\normalsize
\caption{Log of the \textit {TESS} observations of PB 6108.\label{tab:obslog}}
\setlength{\tabcolsep}{0.3in}
\centering
\begin{tabular}{@{}ccccccccc@{}}
\hline
ObsID& Sector &Start time  (UTC)      & End time (UTC)   \\
\hline 
 TIC 610957817 & 42  & 2021-08-21T04:38:56.27   & 2021-09-14T18:24:43.91     \\
               & 43  & 2021-09-16T16:06:48.36   & 2021-10-11T07:33:08.29      \\
               & 70  & 2023-09-20T21:00:28.64   & 2023-10-16T07:22:34.68     \\
\hline
\end{tabular}
\end{table*}

\begin{figure*}
\centering
\subfigure[]
{\includegraphics[width=0.84\textwidth]{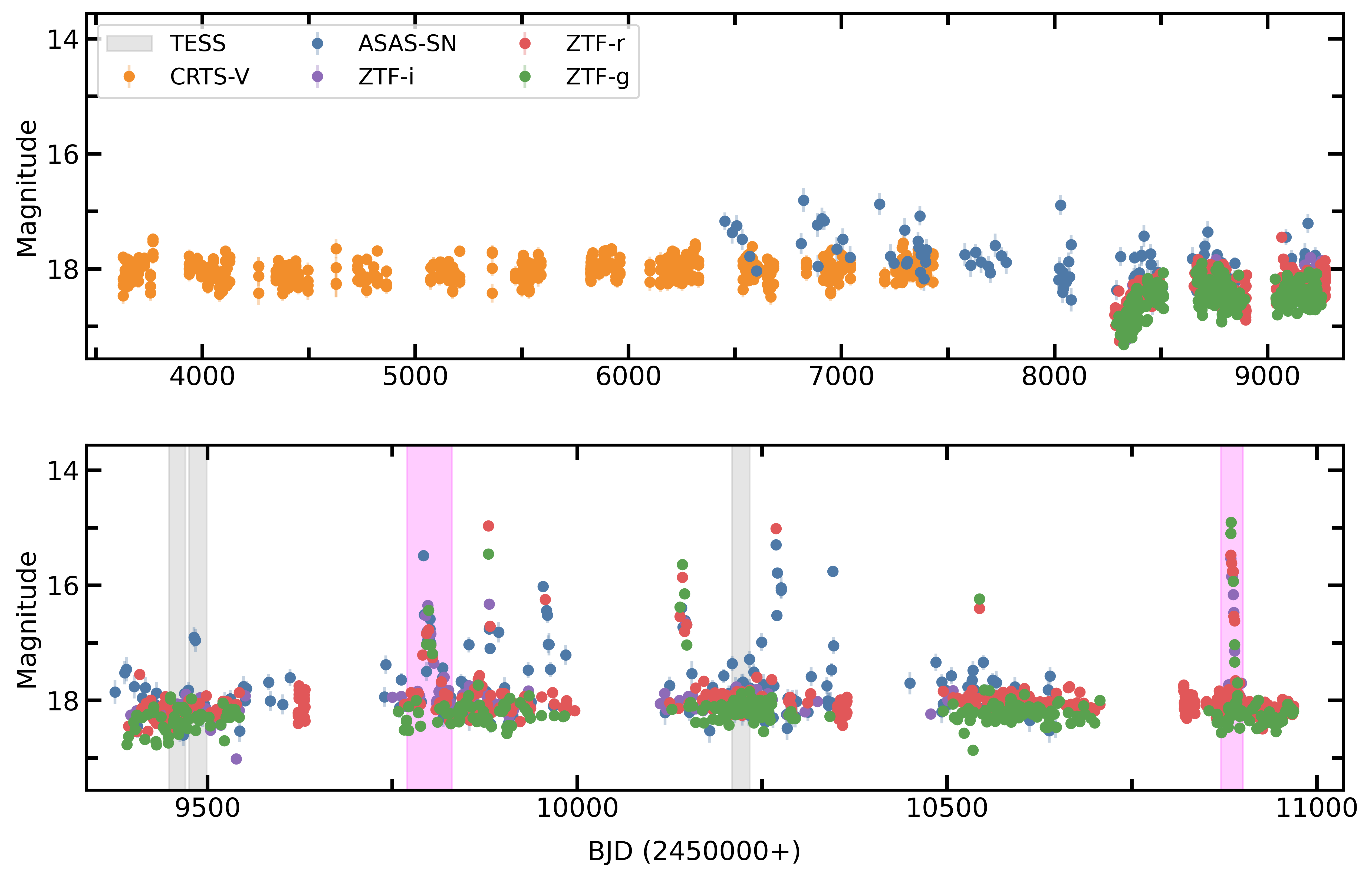}\label{fig:longtermlc_PB6108}}
\subfigure[]
{\includegraphics[width=0.41\textwidth]{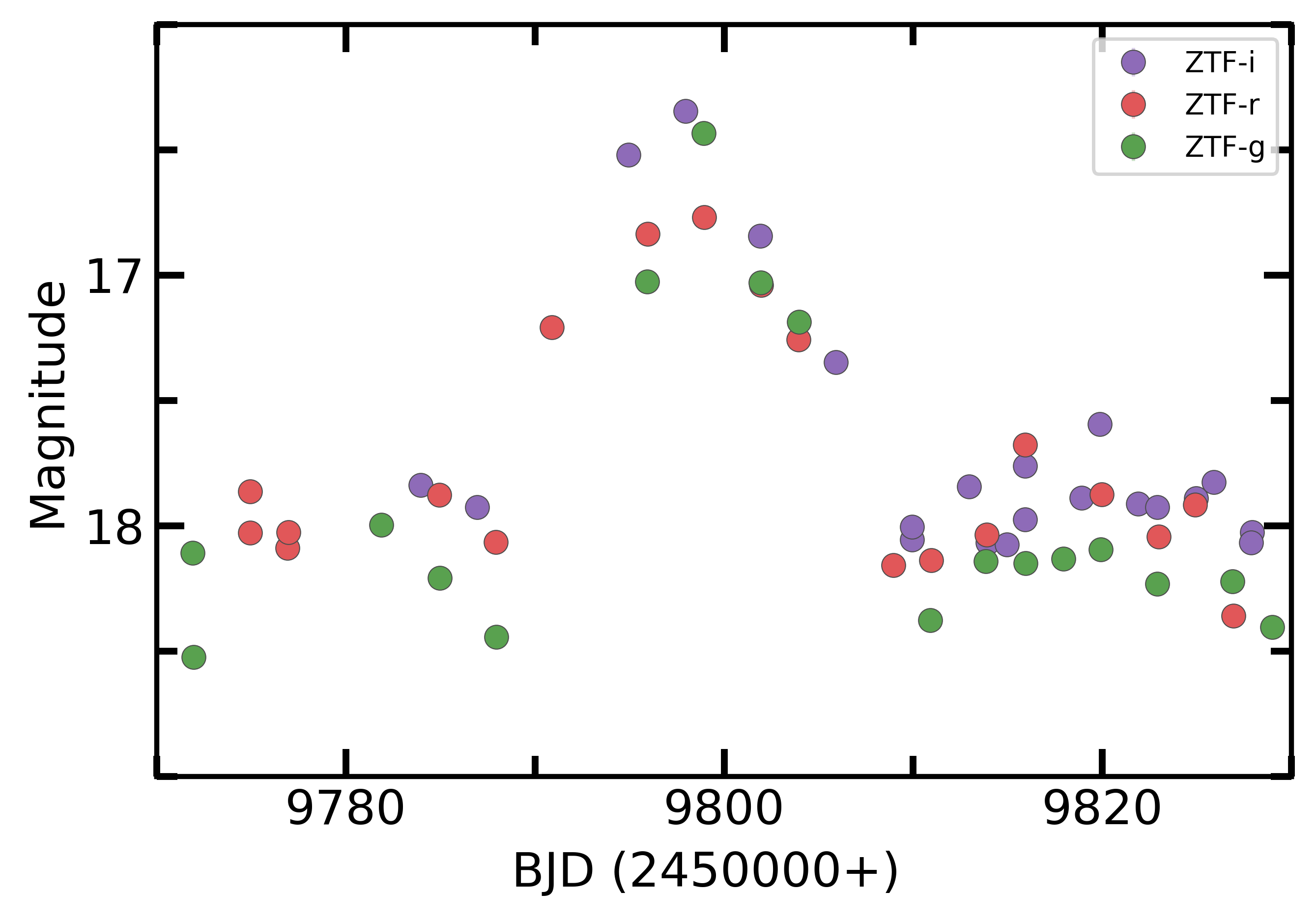}\label{fig:ztflc_ob1_PB6108}}
\subfigure[]
{\includegraphics[width=0.41\textwidth]{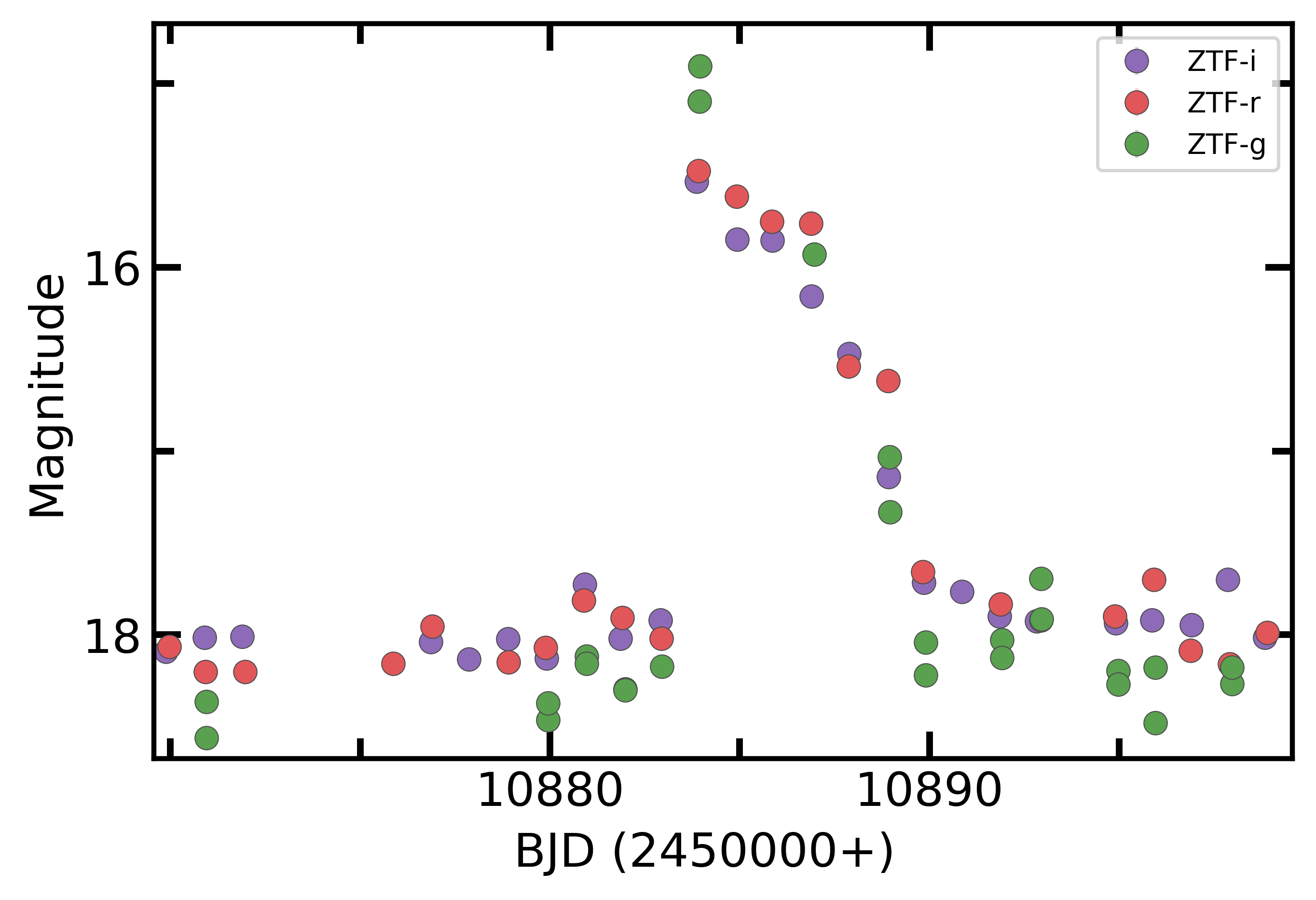}\label{fig:ztflc_ob2_PB6108}}
\caption{(a) Long-term light curve of PB 6108 obtained from CRTS, ASAS-SN, and ZTF, where the shaded grey region indicates the time span of the \textit {TESS} observations in sectors 42, 43, and 70. Panels (b) and (c) show zoomed-in views of the ZTF light curve during the magenta-shaded outburst intervals. } 
\end{figure*}

Among magnetic CVs, the subtype known as the intermediate polar \citep[IP;][]{Patterson94} possesses a WD magnetic field typically less than $10^7$ G, which is not strong enough to completely disrupt the accretion disc, as it does in the polar subclass, where stronger fields (more than $10^7$ G) prevent disc formation entirely \citep{Cropper90}. In IPs, the matter in the accretion column impacts the poles of the WD with supersonic velocities, creating strong shocks that produce cyclotron radiation in the optical/infrared and thermal bremsstrahlung in the X-rays. The optical and X-ray signals in IPs are modulated on multiple frequencies, arising from interactions between fundamental spin ($P_\omega$) and orbital ($P_\Omega$) periods. The existence of multiple periodic components is a key diagnostic tool for identifying the IP nature of candidates in this class.

PB 6108 was classified as a CV based on the detection of strong double-peaked Balmer and Helium emission lines in the LAMOST spectrum \citep{Hou20}. Preliminary periods of $\sim$ 0.9789 h and $\sim$ 2.567 h were reported by \cite{Inight23} for PB 6108, with a tentative classification of IP,  without identifying the origin of either period. Despite these efforts, a detailed study of this system has been lacking to date, leaving a gap in our understanding of its true nature.  To address this gap, the first detailed study of PB 6108 is presented, using long, uninterrupted, high-precision Transiting Exoplanet Survey Satellite (\textit {TESS}) observations.

The article is structured as follows: the observations and data reduction are summarized in the next section. Section \ref{sec:analysis} contains analyses and the results. Finally, the discussion and conclusions are presented in Sections \ref{sec:disc} and \ref{sec:conc}, respectively.

\begin{figure*}
\centering
\includegraphics[width=0.92\textwidth]{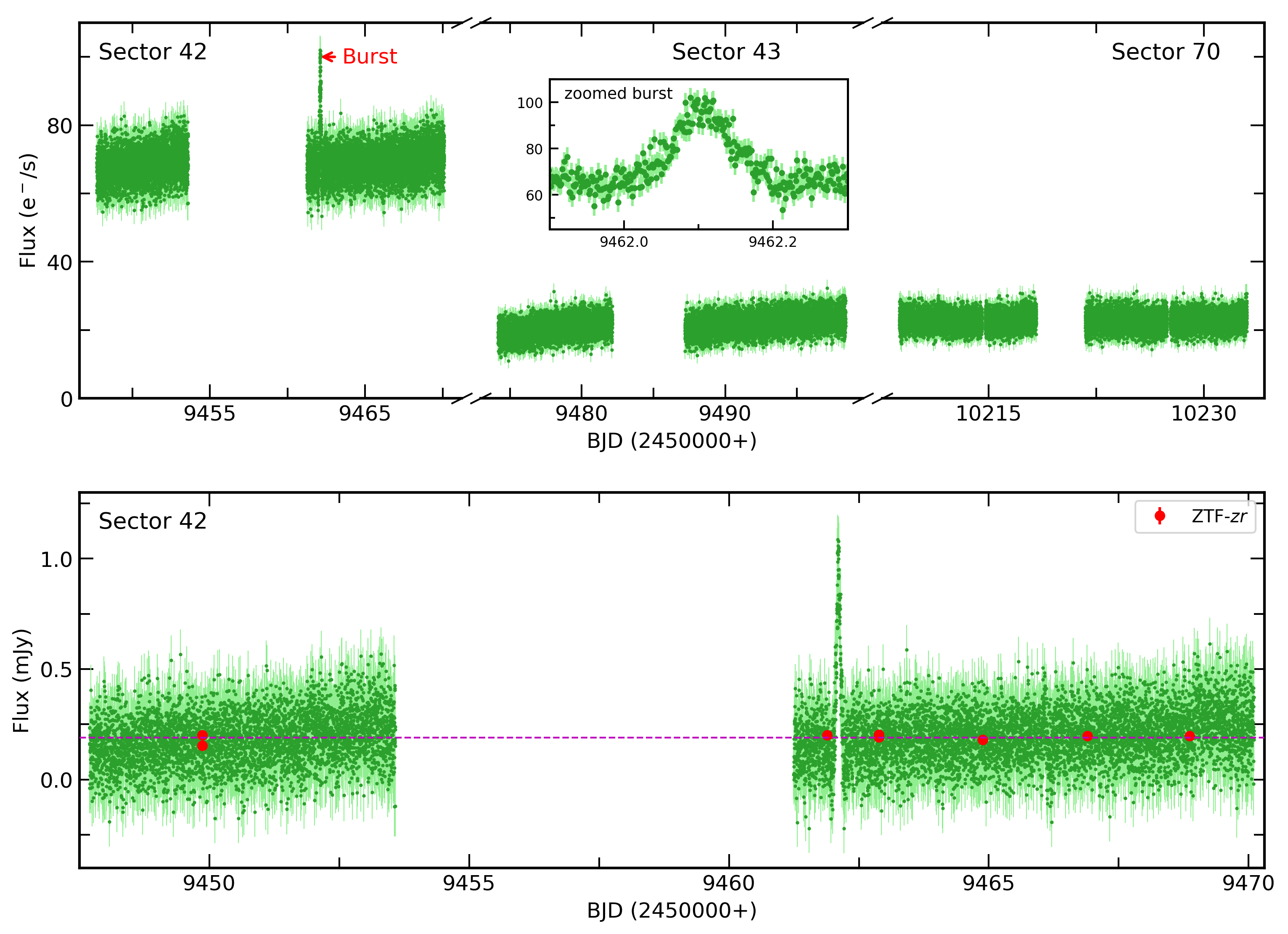}
\caption{{\textit Top:} \textit {TESS} light curves of PB 6108 for sectors 42, 43, and 70. The inset panel shows a zoomed-in view of the burst observed in sector 42. {\it Bottom:} \textit{TESS} sector 42 light curve of PB~6108,  with the flux scale calibrated using contemporaneous ZTF-$zr$ photometry (red points). The dashed line marks the quiescent level.} 
\label{fig:tesslc_PB6108}
\end{figure*}


\section{Observations and data reduction}\label{sec:obs}
PB 6108 was observed by \textit {TESS} with a cadence of 2 min across sectors 42, 43, and 70.  The data are publicly available from the Mikulski Archive for Space Telescopes (MAST)\footnote{\url{https://mast.stsci.edu/portal/Mashup/Clients/Mast/Portal.html}} with identification number `TIC 610957817'. A detailed description of \textit {TESS} is provided by \cite{Ricker15}. Table \ref{tab:obslog} summarizes the \textit {TESS} observations of PB 6108. Only data points with `QUALITY flag' = 0 were retained, as non-zero QUALITY flags indicate anomalous events in the FITS files. The simple aperture photometry (SAP) flux was adopted for our analysis.

\begin{table*}[!t]
\centering
\normalsize
\setlength{\tabcolsep}{0.1in}
\caption{Periods corresponding to dominant peaks identified in the LS power
spectra of PB 6108.}
\label{tab:ps}
\begin{tabular}{l l c c c c c c}
\hline\hline
& Sector & \multicolumn{6}{c}{Periods} \\
\cline{3-8}
 & & $P_{\Omega}$ & $P_{2\Omega}$ & $P_{(\omega-\Omega)}$ & $P_{\omega}$ & $P_{2\omega}$ & $P_{3\omega}$ \\
 & & (h) & (h) & (s) & (s) & (s) & (s) \\
\hline
 & 42 & $3.114 \pm 0.003$ & $1.5570 \pm 0.0005$ & $5139.7 \pm 2.9$ & $3524.7 \pm 0.4$ & $..$ & $..$ \\
 & 43 & $3.115 \pm 0.001$ & $1.5559 \pm 0.0006$ & $5139.7 \pm 1.4$ & $3524.2 \pm 0.2$ & $1762.2 \pm 0.1$ & $1174.8 \pm 0.1$ \\
 & 70 & $3.111 \pm 0.004$ & $1.5562 \pm 0.0003$ & $5140.8 \pm 2.9$ & $3523.9 \pm 0.3$ & $1762.1 \pm 0.1$ & $1174.9 \pm 0.1$ \\ 
  & 42+43 & $3.113 \pm 0.001$ & $1.5563 \pm 0.0002$ & $5140.1 \pm 0.7$ & $3524.4 \pm 0.1$ & $1762.2 \pm 0.1$ & $1174.9 \pm 0.1$ \\
\hline
\end{tabular}
\end{table*}

Publicly available data from the Catalina Real-Time Transient Survey  \citep[CRTS\footnote{\url{http://nesssi.cacr.caltech.edu/DataRelease/}};][]{Drake09},  the All-Sky Automated Survey for Supernovae \citep[ASAS-SN\footnote{\url{https://asas-sn.osu.edu/variables}};][]{Shappee14, Kochanek17}, and the  Zwicky Transient Facility \citep[ZTF\footnote{\url{https://irsa.ipac.caltech.edu/cgi-bin/Gator/nph-dd}};][]{Bellm19, Graham19, Dekany20} were also utilized to examine the long-term behavior of PB 6108.


\section{Analysis and results}\label{sec:analysis}

The long-term light curve of PB 6108, obtained from CRTS, ASAS-SN, and ZTF, shows a quiescent phase lasting $\sim$ 16 yr, followed by frequent outbursts, as shown in Figure \ref{fig:longtermlc_PB6108}.     Both long and short outbursts are visible, with brightness increasing by approximately 1.5 mag and 2.5 mag, respectively. Zoomed-in views of the magenta-shaded regions corresponding to the long and short outbursts, are shown in Figures \ref{fig:ztflc_ob1_PB6108} and \ref{fig:ztflc_ob2_PB6108}, respectively. The shaded grey regions are corresponding to \textit {TESS} observations for three sectors 42, 43, and 70. A zoomed-in view of the light curves from these three sectors is shown  in the upper panel of Figure \ref{fig:tesslc_PB6108}. A brightening feature is observed in the light curve of sector 42, lasting $\sim$ 0.3 d. No such burst-like features are observed in sectors 43 and 70. The ZTF light curve corresponding to the same epoch as \textit {TESS} sector 42 does not show any burst feature, likely due to the sparse cadence of ZTF observations.

\begin{figure*}
\centering
\subfigure
{\includegraphics[width=0.72\textwidth]{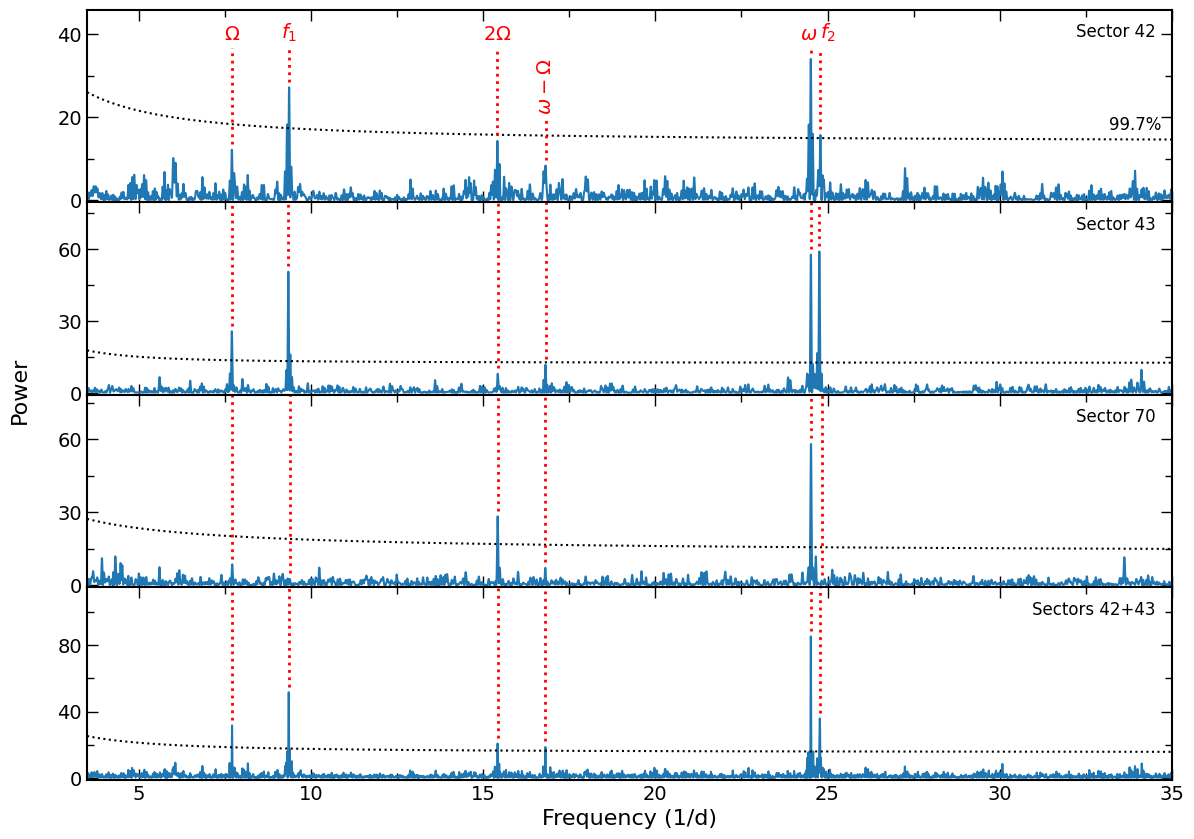}}
\subfigure
{\includegraphics[width=0.72\textwidth]{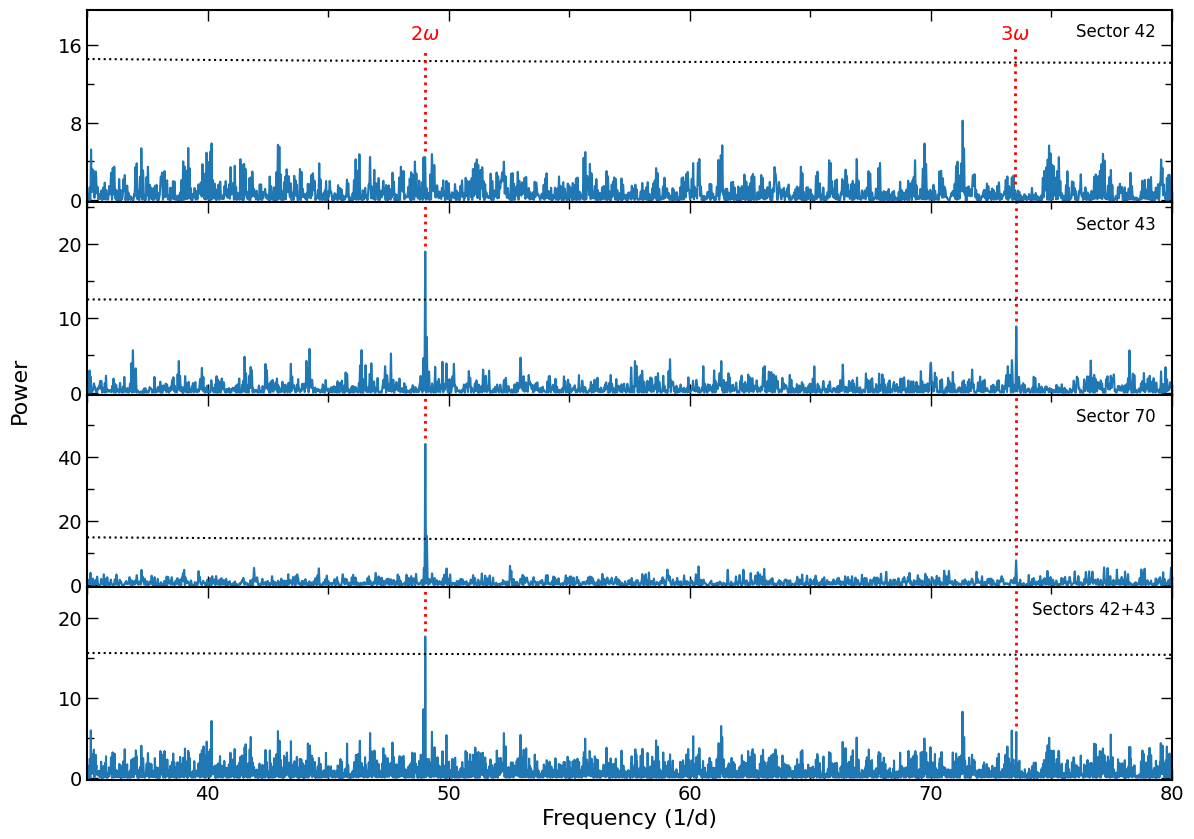}}
\caption{\textit {TESS} power spectra of PB 6108 obtained from the data of sectors 42, 43, and 70, as well as from the combined data set  sectors (42+43), with identified frequencies marked.  The black dotted line represents the global 99.7 \% significance level, derived for each data set.} 
\label{fig:tessps_PB6108}
\end{figure*}

\begin{figure*}
\centering
\subfigure[]
{\includegraphics[width=0.48\textwidth]{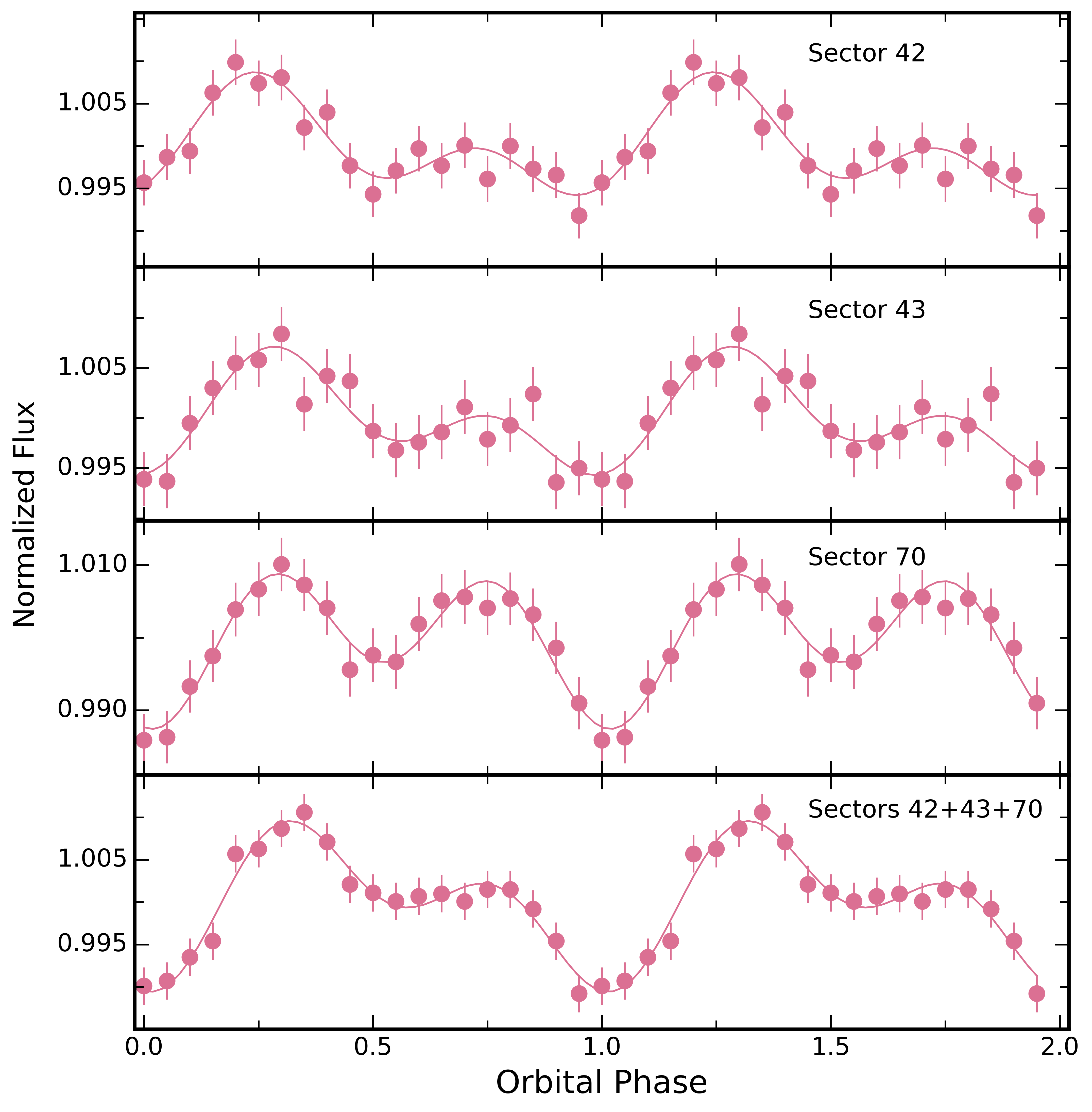}}
\subfigure[]
{\includegraphics[width=0.48\textwidth]{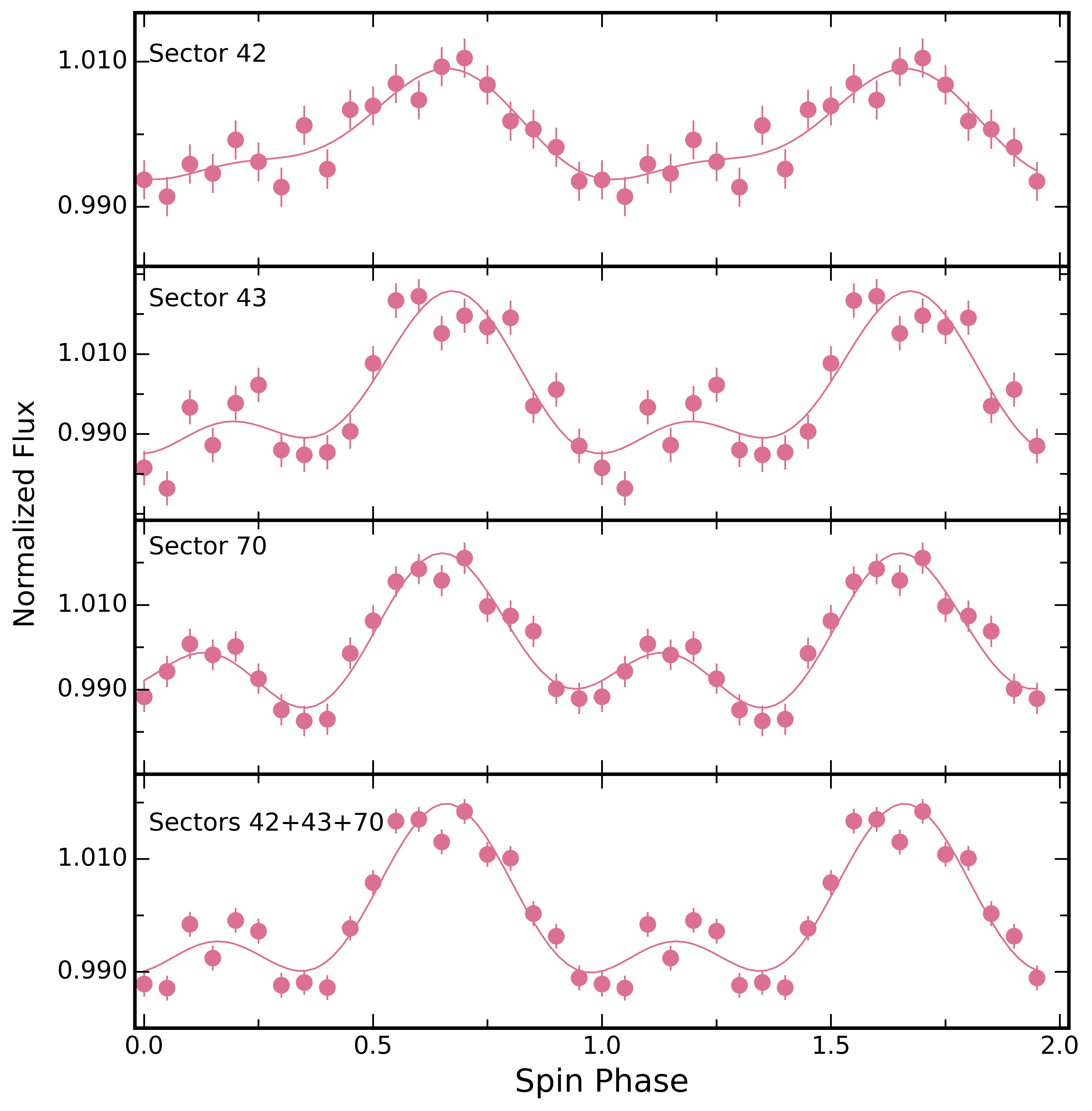}}
\caption{(a) Orbital and (b) spin-phased light curves of PB 6108 obtained from the data of sectors 42, 43, and 70, as well as from the combined data set,  with a phase bin of 0.05.  } 
\label{fig:tessflc_PB6108}
\end{figure*}

To determine the periodic behavior of the light curve, the power spectra corresponding to the quiescent-phase \textit {TESS} light curves (sectors 42, 43, 70, and combined 42+43) were computed using the Lomb-Scargle \citep[LS;][]{Lomb76, Scargle82} periodogram,    as implemented in \textsc{astropy}. The \textit {TESS} power spectra for sectors 42, 43, 70, and 42+43, are shown in Figure \ref{fig:tessps_PB6108}, where the positions of the identified frequencies are marked. A prominent frequency at $\sim$ 24.5 c/d is observed in all individual sectors as well as in the combined sectors (42+43) data, along with its harmonics at $\sim$ 49 c/d and $\sim$ 73.5 c/d. This dominant frequency, corresponding to a period of $\sim$ 3524 s, can be interpreted as the spin period of the WD. The power spectrum also shows significant peaks at $\sim$ 7.7 c/d (3.1 h) and $\sim$ 15.4 c/d (1.55 h), the latter being almost exactly twice the frequency of the former. Both signals are present in all three sectors, with the $\sim$ 1.55 h peak being most prominent in sector 70. Phase-folding the light curve at 3.1 h produces a clear double-humped profile with two distinct maxima and minima per cycle (see Figure \ref{fig:tessflc_PB6108}; discussed in detail below). This double-peaked morphology is most clearly seen in the sector 70 folded light curve, consistent with the stronger harmonic detected in that sector's periodogram. This confirms that the 1.55 h signal is the first harmonic of the underlying 3.1 h periodicity. The 3.1 h periodicity is thus interpreted as the orbital period of the system. With the spin and orbital periods identified above, the $\sim$ 5140 s   period can be interpreted as the beat period of the system, which is also observed in the power spectrum of all sectors.  These observed peaks are found to be significant, lying above the global 99.7\% significance level in the combined sectors 42+43 data.  The significance of the observed peaks was assessed following \citet{Vaughan10}. For each data set, the noise continuum of the LS periodogram was modelled as a power law plus a constant and fitted by maximum likelihood, with frequencies close to all candidate signals excluded from the fit. A total of 10000 light curves were then simulated from the best-fitting model using the method of \citet{Timmer95} with white noise drawn from the flux uncertainties, and sampled at the observed times. Local significances were obtained by comparing the observed power at each candidate frequency with the simulated power at the same frequency, while global significances were derived from the distribution of the maximum simulated power relative to the noise model. The global 99.7\% significance levels are shown for each data set (see Figure \ref{fig:tessps_PB6108}). The identified frequencies $\Omega$, $2\Omega$, $\omega-\Omega$, $\omega$, $2\omega$, and $3\omega$ are summarized in Table~\ref{tab:ps}, where the uncertainties correspond to the standard deviations obtained from 1000 Monte Carlo simulations in which the best-fitting sinusoid was injected into simulated noise light curves.  In addition to these frequencies, a prominent significant peak ($ f1$) is observed at $\sim$ 9.37 c/d in sectors 42, 43, and 42+43. This frequency differs from the expected $\omega-2\Omega$ ($\sim$ 9.09 c/d) frequency by 0.28 c/d, several times the frequency resolution of a single sector, and therefore cannot be identified with it. Another strong significant peak ($f2$) is detected at $\sim$ 24.8 c/d in sectors 42, 43, and 42+43. This frequency is very close to the spin frequency, but does not clearly correspond to a combination of the spin and orbital frequencies. However, both peaks are absent in sector 70, raising the possibility that these signals originate from a nearby star blended in the \textit{TESS} aperture.

\begin{figure*}
\centering
\subfigure[]{
    \includegraphics[width=0.3\textwidth]{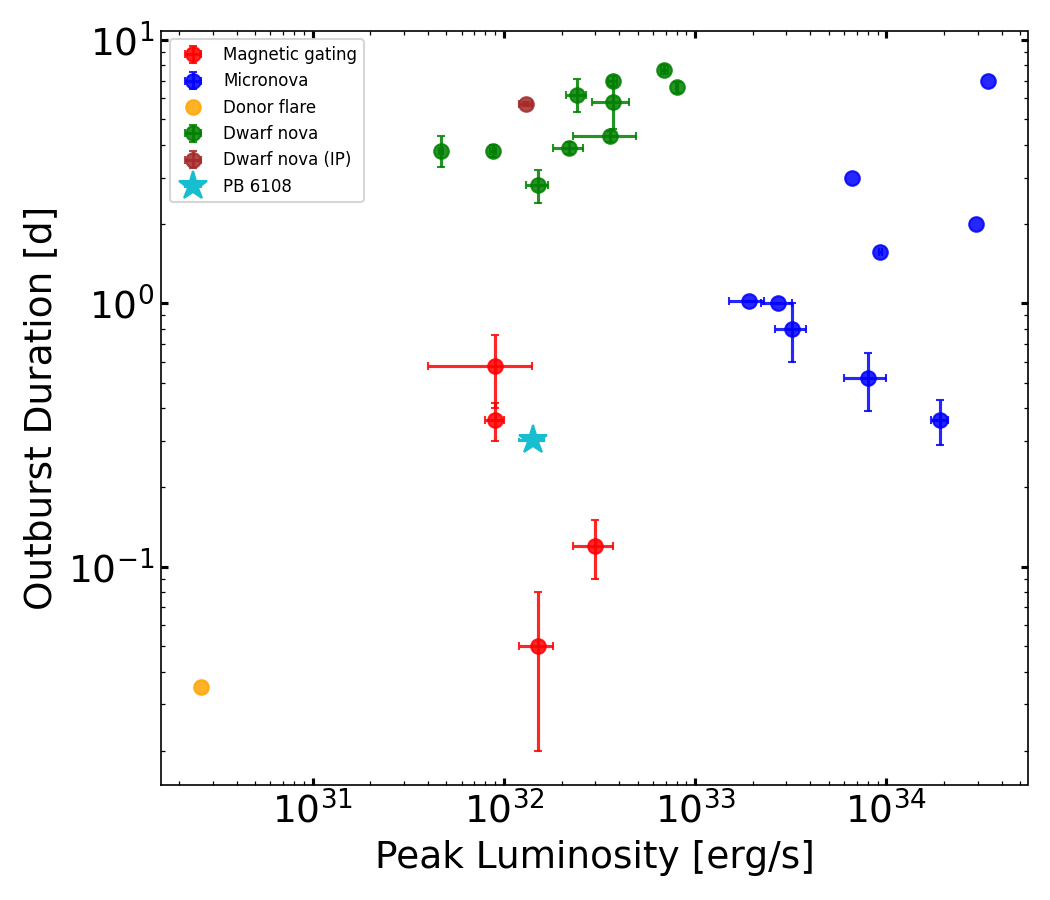}
}
\hfill
\subfigure[]{
    \includegraphics[width=0.3\textwidth]{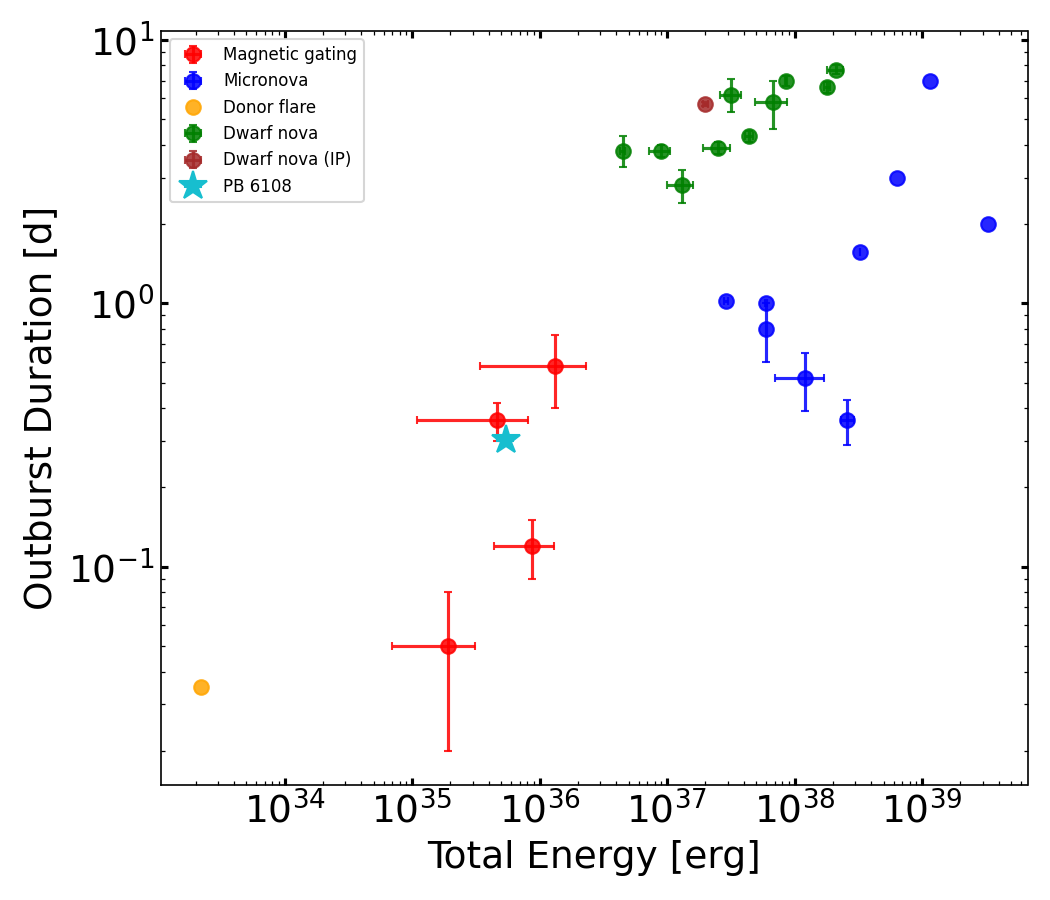}
}
\hfill
\subfigure[]{
    \includegraphics[width=0.3\textwidth]{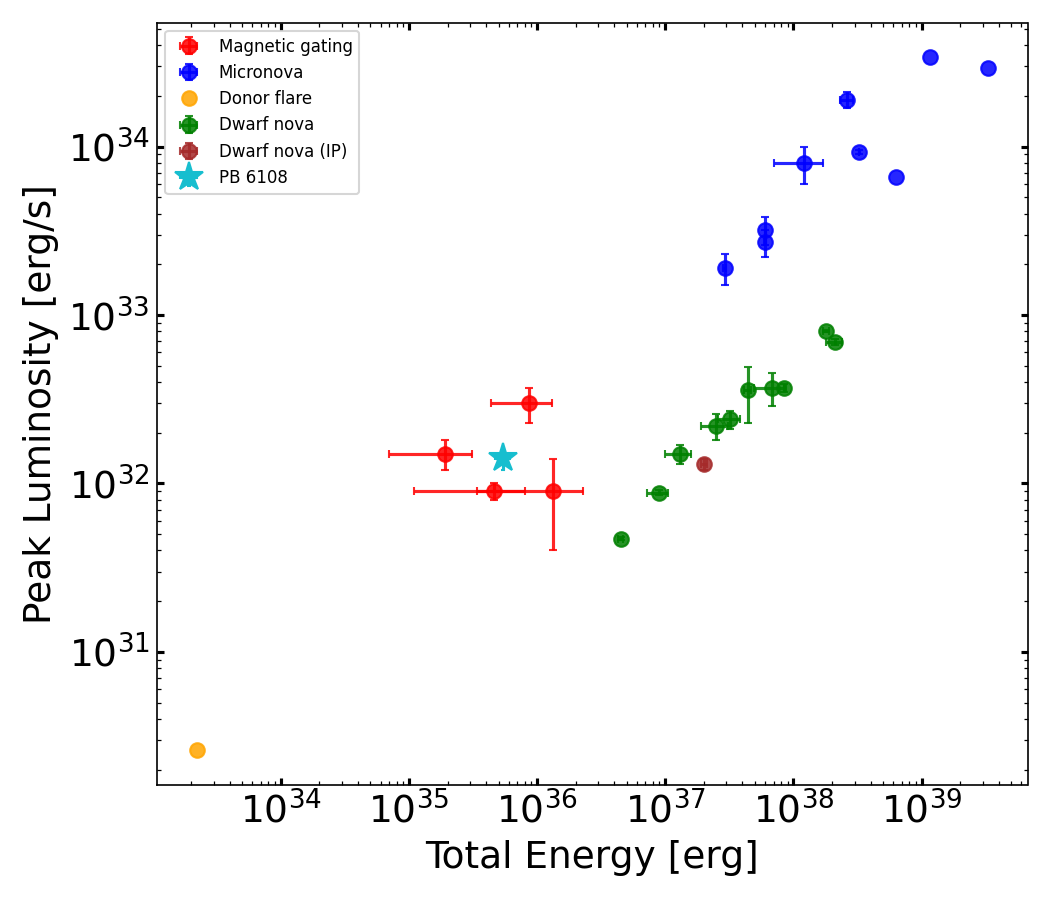}
}
\caption{Burst properties of a sample of CVs (listed in Table \ref{tab:sample_outbursts}), including PB 6108, which is shown as a cyan star.}
\label{fig:burstparm}
\end{figure*}

\begin{table*}[!htbp]
\small
\centering
\caption{Properties of the bursts in the comparison sample of CVs, including PB 6108.}
\label{tab:sample_outbursts}
\begin{tabular}{lccccc}
\hline\hline
Object & Outburst type & Peak luminosity & Total energy & Duration \\
       &               & (erg s$^{-1}$)  & (erg)        & (days)   \\
\hline
MQ Dra            & Donor flare     & $2.6\times10^{30}$            & $2.2\times10^{33}$            & $0.035$ \\
V1504 Cyg         & Dwarf nova      & $(3.6 \pm 1.3)\times10^{32}$  & $(4.4 \pm 0.3)\times10^{37}$  & $4.3 \pm 0.2$ \\
IX Dra            & Dwarf nova      & $(2.2 \pm 0.4)\times10^{32}$  & $(2.5 \pm 0.6)\times10^{37}$  & $3.9 \pm 0.2$ \\
WX Hyi            & Dwarf nova      & $(1.5 \pm 0.2)\times10^{32}$  & $(1.3 \pm 0.3)\times10^{37}$  & $2.8 \pm 0.4$ \\
SS UMi            & Dwarf nova      & $(8.8 \pm 0.3)\times10^{31}$  & $(8.9 \pm 1.7)\times10^{36}$  & $3.8 \pm 0.2$ \\
FS Aur            & Dwarf nova (IP) & $(1.3 \pm 0.1)\times10^{32}$  & $(2.0 \pm 0.1)\times10^{37}$  & $5.7 \pm 0.1$ \\
YZ Cnc            & Dwarf nova      & $(3.7 \pm 0.8)\times10^{32}$  & $(6.8 \pm 1.9)\times10^{37}$  & $5.8 \pm 1.2$ \\
V485 Cen          & Dwarf nova      & $(4.7 \pm 0.1)\times10^{31}$  & $(4.5 \pm 0.2)\times10^{36}$  & $3.8 \pm 0.5$ \\
VW Hyi            & Dwarf nova      & $(2.4 \pm 0.3)\times10^{32}$  & $(3.2 \pm 0.6)\times10^{37}$  & $6.2 \pm 0.9$ \\
X Leo             & Dwarf nova      & $(8.0 \pm 0.1)\times10^{32}$  & $(1.8 \pm 0.1)\times10^{38}$  & $6.6 \pm 0.3$ \\
BI Ori            & Dwarf nova      & $(3.7 \pm 0.2)\times10^{32}$  & $(8.5 \pm 0.1)\times10^{37}$  & $7.0 \pm 0.3$ \\
AT Cnc            & Dwarf nova      & $(6.9 \pm 0.3)\times10^{32}$  & $(2.1 \pm 0.3)\times10^{38}$  & $7.7 \pm 0.3$ \\
TV Col            & Micronova       & $(0.8 \pm 0.2)\times10^{34}$  & $(1.2 \pm 0.5)\times10^{38}$  & $0.52 \pm 0.13$ \\
EI UMa            & Micronova       & $(1.9 \pm 0.2)\times10^{34}$  & $(2.6 \pm 0.3)\times10^{38}$  & $0.36 \pm 0.07$ \\
ASASSN-19bh       & Micronova       & $3.4\times10^{34}$            & $11.6\times10^{38}$           & $6.96$ \\
CP Pup            & Micronova       & $(0.32 \pm 0.06)\times10^{34}$& $0.6\times10^{38}$            & $0.8 \pm 0.2$ \\
PBC J0801.2-4625  & Micronova       & $2.94\times10^{34}$           & $3.3\times10^{39}$            & $2$ \\    
DW Cnc            & Micronova       & $6.6\times10^{33}$            & $ > 6.38\times10^{38}$        & $3$ \\
V515 And          & Micronova       & $(2.7 \pm 0.5)\times10^{33}$  & $(6.0 \pm 0.1)\times10^{37}$  & $1.001$ \\
                  & Micronova       & $(1.9 \pm 0.4)\times10^{33}$  & $(2.9 \pm 0.1)\times10^{37}$  & $1.019$ \\
IGR J17014-4306   & Micronova       & $(9.3 \pm 0.2)\times10^{33}$  & $(3.25 \pm 0.01)\times10^{38}$& $1.56$ \\
CTCV J0333-4451   & Magnetic gating & $(0.9 \pm 0.5)\times10^{32}$  & $(13.2 \pm 9.8)\times10^{35}$ & $0.58 \pm 0.18$ \\
TW Pic            & Magnetic gating & $(1.5 \pm 0.3)\times10^{32}$  & $(1.9 \pm 1.2)\times10^{35}$  & $0.05 \pm 0.03$ \\
MV Lyr            & Magnetic gating & $(3.0 \pm 0.7)\times10^{32}$  & $(8.7 \pm 4.3)\times10^{35}$  & $0.12 \pm 0.03$ \\
V1025 Cen         & Magnetic gating & $(0.9 \pm 0.1)\times10^{32}$  & $(4.6 \pm 3.5)\times10^{35}$  & $0.36 \pm 0.06$ \\
PB 6108           & Magnetic gating & $ (1.4\pm 0.2)\times10^{32}$  & $ (5.4\pm 0.8)\times10^{35}$          & $0.3$ \\
\hline
\end{tabular}
\end{table*}

\begin{figure}
\centering
\includegraphics[width=0.48\textwidth]{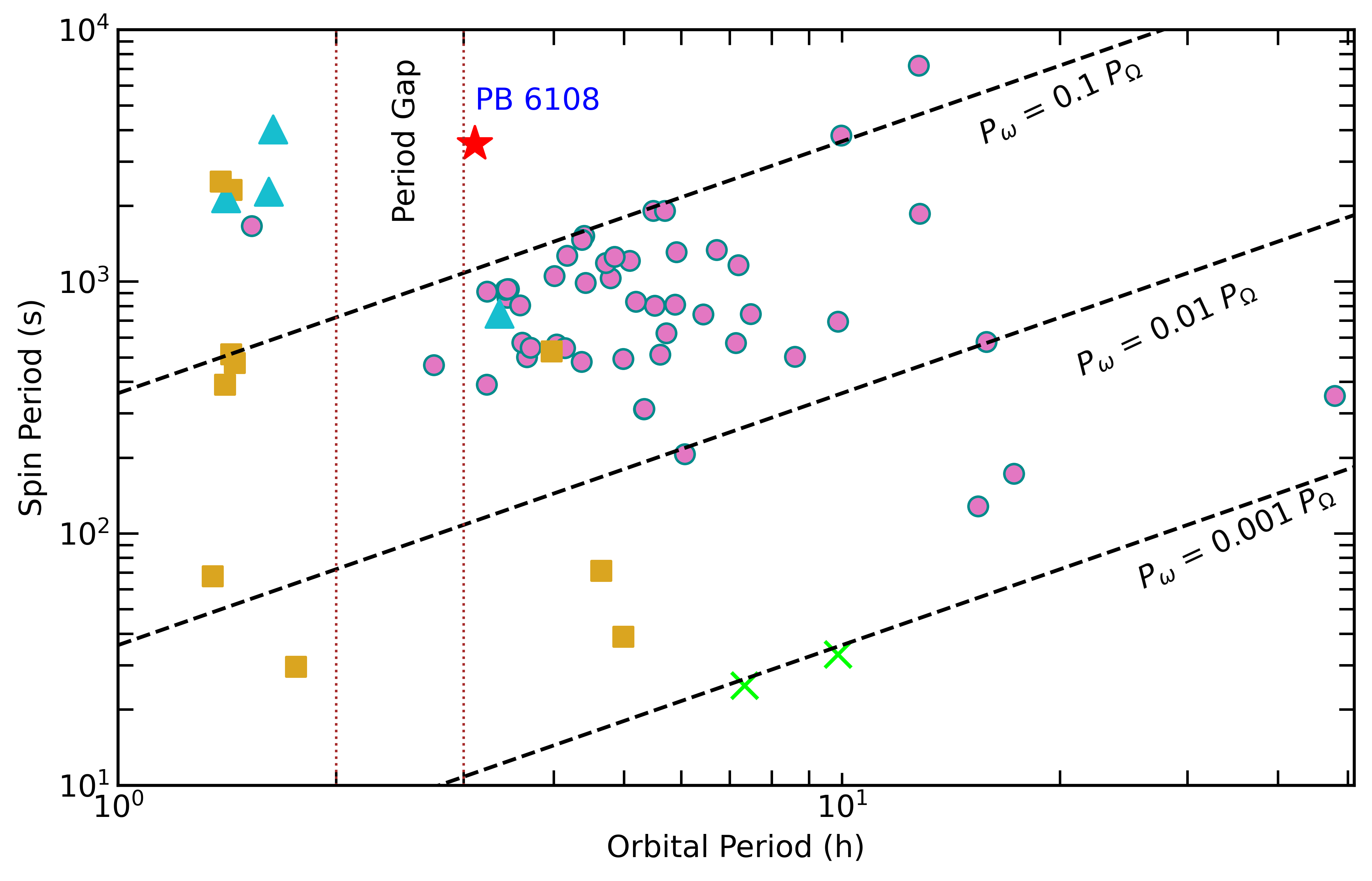}
\caption{Spin-to-orbital period distribution of confirmed IPs. Light green crosses indicate propeller systems, while golden squares denote low-luminosity IPs. Triangles represent four IPs with detected magnetic gating bursts. The red star marks PB 6108 identified from the present study.} 
\label{fig:dist_IPs}
\end{figure}

To test for contamination, the localization tool \texttt{TESS\_Localize}, which is designed to identify the true source of variability detected in \textit{TESS} data, was used  \citep{Higgins23}. \cite{Higgins23}  showed that even stars located several pixels outside a photometric aperture can produce significant contaminating signals in the extracted light curves. A variable source contributes to the variability of each pixel in proportion to the fraction of its light falling on that pixel. After removing  common systematics using principal components, the amplitude of each detected frequency is measured in every pixel of the Target Pixel File, and this amplitude pattern is fitted with the \textit{TESS} pixel response function to locate the source of variability.  The fitted position is then compared with those of nearby \textit{Gaia} DR3 sources \citep{Gaiacollaboration_gaia_16, Gaiacollaboration_DR3_23}. In addition, per-pixel amplitude maps were constructed by fitting a multi-sinusoid model containing all detected frequencies to the flux time series of every pixel (not shown).
 In all three sectors, the orbital and spin signals and their harmonics, when fitted individually, localize to within 0.51 pixel (10.7 arcsec) of PB~6108, while a simultaneous fit of these signals together with the beat frequency localizes to within 0.08$-$0.18 pixel (1.8$-$3.7 arcsec) of PB~6108. The 9.37 c/d and 24.8 c/d signals localize within 0.31 pixel ($\sim$ 6.4 arcsec) of PB 6108. In contrast, the nearest other \textit{Gaia} DR3 source lies 29 arcsec (1.39 pixels) away.  The beat signal is too weak in individual pixels to be localized separately; nevertheless, in all three sectors its amplitude map peaks on the same pixel as the spin signal and its spatial distribution correlates with that of the spin signal. Its association with PB~6108 is supported by its frequency relation to the spin and orbital signals. In the six-pixel SPOC aperture of sector~42, the amplitude maps of the 9.37 c/d and 24.8 c/d signals peak on the same pixel as the spin signal and show no excess amplitude at the positions of any neighbouring star. This is consistent with the power spectra of the pixels dominated by the neighbouring brightest stars, none of which showed these frequencies. The periodograms of the background flux from nearby source-free pixels outside the aperture were also found to be featureless at these frequencies. In the two-pixel aperture of sector~43, both signals are detected in both pixels, with pixel-to-pixel amplitude ratios comparable to those of the spin and orbital signals. In sector~70, they are absent while the spin signal remains strong, which seems to be a genuine change in the signal content. Although the aperture contains a non-variable contribution from neighbouring stars (see below), the spin and orbital signals and their harmonics originate from PB~6108, and the 9.37 c/d and 24.8 c/d signals are also most likely associated with it. Neither of these two frequencies, however, can be expressed as a combination of the spin and orbital frequencies, so their physical origin remains uncertain.

The periodic variability in PB 6108 was further investigated by folding the light curves over derived orbital and spin periods, using an arbitrary zero-point epoch of BJD = 2459447.69520 (the first data point of the \textit {TESS} observations) as the reference epoch. The phased light curves were generated with a phase bin of 0.05, and are presented in Figure \ref{fig:tessflc_PB6108}. The orbital and spin-phased light curves exhibit non-sinusoidal, double-peaked modulations, with two maxima and two minima per cycle during both the orbital and WD rotational motion.  This double-peaked morphology is also supported by the LS power spectra, which show significant power at the harmonics of both the orbital and spin frequencies, in addition to the fundamentals themselves, consistent with the non-sinusoidal nature of both modulations.

Following the general approach used in recent studies of short optical bursts in CVs (e.g. \citealt{Scaringi22b}; \citealt{Ilkiewicz24}; \citealt{Irving24}; \citealt{Veresvarska24,Veresvarska25}; \citealt{Rao26}), the \textit {TESS} light curve of PB 6108 was calibrated against contemporaneous ground-based photometry.  The ZTF-$r$ band light curve was used as the ground-based reference for calibration, as this provides a sufficient number of data points covering the time interval of \textit {TESS} sector 42. The calibrated light curve is shown in bottom panel of Figure \ref{fig:tesslc_PB6108}. For each ZTF epoch falling within the \textit {TESS} observing window, the \textit {TESS} exposures within $\pm 29$ min of that epoch were identified, and their mean flux was computed. The $zr$-band fluxes were then used to compute the per-epoch ZTF-to-\textit{TESS} flux ratio. The resulting ratios were combined using an inverse-variance-weighted average, yielding a calibration ratio of $R=(2.77\pm 0.24)\times10^{-6}$ $\,\mathrm{Jy\,(e^{-}/\,s)^{-1}}$ from eight matched epochs. As all matched epochs were obtained during quiescence and span only a narrow range of \textit{TESS} flux, a free-intercept fit could not usefully constrain any constant offset between the two data sets, and the zero-intercept ratio was adopted. 

The large \textit{TESS} pixels include flux from several neighbouring stars. The dominant contaminating source is \textit{Gaia} DR3 2557191577777306752 (ZTF-$zr$ = 14.5), located 40.4 arcsec from PB~6108, which is $\sim$ 28 times brighter than PB~6108 (ZTF-$zr$ = 18.1), and contributes $\sim$ 60 \% of the flux in the sector~42 aperture, as estimated by modelling the \textit{TESS} PSF as a Gaussian with FWHM = 30$-$50 arcsec ($\sigma = 0.6$--$1.0$ pixel).  Three other neighbours, \textit{Gaia} DR3 2557191474698091520, \textit{Gaia} DR3 2557191577776849280, and \textit{Gaia} DR3 2557191818295474432 (ZTF-$zr$ = 16.5$-$18.4; 29--43 arcsec away) contribute $\sim$ 4--12 \% each, while the brightest star in the cutout \textit{Gaia} DR3 2557192264972072832 (ZTF-$zr$ = 13.4; 91.6 arcsec away) contributes less than 1.5 \%, and all other stars less than 0.5 per cent each. The ZTF-$r$ band light curves of these neighbours show no significant variability (rms scatter 0.02$-$0.05 mag, compared with 0.46 mag for PB~6108), suggesting that their contribution to the \textit{TESS} aperture flux is constant. The \textit{TESS} pipeline crowding metric for sector~42 (\texttt{CROWDSAP}\,$= 0.103$, compared with 0.25 and 0.28 in sectors~43 and 70) shows that only $\approx$ 10 \% of the flux in the aperture comes from PB~6108. This explains the higher count rate in sector~42 compared with sectors~43 and 70, although the ZTF brightness of PB~6108 remained similar. As the contaminating flux is constant, it does not affect the quiescent level, which is fixed by ZTF. However, it makes the burst appear weaker than it is, since the burst comes only from PB 6108. The flux above quiescence was therefore divided by \texttt{CROWDSAP}. The burst boundaries were then identified using the Bayesian Blocks algorithm \citep{Scargle98, Scargle13} to identify the start and end times of the outburst. The start and end times of the outburst were found to be BJD $2459461.92590$ and BJD $2459462.22869$, respectively, corresponding to a duration of  $\sim$ $0.3\,\mathrm{d}$ ($7.2\,~\mathrm{h}$). The quiescent baseline flux was taken as the median of all out-of-burst points. Adopting a \textit{Gaia}\footnote{\url{https://gea.esac.esa.int/archive/}} DR3 parallax distance of 670$\pm$65 $\mathrm{pc}$ and the nominal \textit{TESS} bandwidth of $500 ~\mathrm{nm}$, and assuming a flat spectrum across the \textit{TESS} bandpass, a peak luminosity of  $(1.41 \pm 0.21) \times 10^{32} \mathrm{erg  ~s^{-1}}$ and a total energy of $(5.40 \pm 0.75) \times 10^{35}\,\mathrm{erg}$ were obtained. The quoted uncertainties include the uncertainty in the ZTF$-$\textit{TESS} calibration factor and the measurement uncertainty of each \textit{TESS} data point, and the uncertainty in the crowding correction, combined in quadrature. As no bolometric correction has been applied and a flat spectrum was assumed when converting flux density to luminosity, these luminosity and energy values likely represent lower limits  to the true quantities.


\section{Discussion}
\label{sec:disc}
Detailed time-resolved analyses were carried out for PB~6108, using high-cadence optical photometric data from \textit {TESS}. Five significant periods are identified in the combined sectors~42+43, including two fundamental periods at $\sim$ 3.1 h and $\sim$ 3524 s, which can be interpreted as the probable orbital and spin periods, respectively. \cite{Inight23} previously reported a preliminary periodicity of $\sim$ 0.9789 h detected in both \textit {TESS} and ZTF data, together with a second signal at $\sim$ 2.567 h seen only in \textit {TESS}, and tentatively suggested an IP classification of this system.  However, they did not associate these two periodicities with any specific physical origin. The $\sim$ 0.9789 h (3524 s) period is identified in the present work as the spin period, providing a physical interpretation for this preliminary detection. With the identified spin and orbital periods, the expected beat period is $\sim$ 5140 s, which is also present in the power spectrum of each sector. This observed beat signal likely arises from reprocessing of the spin-modulated emission by structures fixed in the orbital frame, such as the stream-disc impact region (the hotspot) or the secondary star \citep{Warner86}. The clear detection of these multi-periodic signals provides evidence that PB 6108 belongs to the IP class of magnetic CVs.  This classification is further supported by the source's absolute magnitude. Using the \textit{Gaia} DR3 distance and $G$-band magnitude, the source has an absolute magnitude $M_{G} \sim 8.95$, which lies closer to the mean absolute magnitude of IPs in the SDSS~I--IV catalogue (mean $= 8.59$, standard deviation $= 1.02$; see table~3 in \citealt{Inight23}) than to the means for the non-magnetic U~Gem or SU~UMa sub-types. No X-ray data are available for PB~6108 except from the \textit{ROSAT} All-Sky Survey, which covered its position but did not detect it. The
$3\sigma$ upper limit on its count rate, derived following \citet{Kraft91}, is $0.056$~cts~s$^{-1}$ (0.1--2.4~keV). Using WebPIMMS\footnote{\url{https://heasarc.gsfc.nasa.gov/cgi-bin/Tools/w3pimms/w3pimms.pl}} and assuming an optically thin thermal plasma (APEC) model with a temperature of $\sim$10~keV and solar abundances, absorbed by the total Galactic column density along the line of sight \citep{HI4PI16}, this corresponds to an unabsorbed flux upper limit of $1.0 \times 10^{-12}$~erg~cm$^{-2}$~s$^{-1}$. As no dedicated X-ray observations exist, it is not yet known whether the X-ray emission is modulated at the spin period. Future X-ray observations will further help to confirm the IP classification through the detection of spin-modulated X-ray emission.

\textit {TESS} light curve of PB~6108 shows a short burst feature with a duration of $\sim$ 0.3 d, a peak luminosity of $\sim$ 1.4$\times10^{32}$~erg~s$^{-1}$, and a total energy of $\sim$ 5.4$\times10^{35}$~erg. Figure \ref{fig:burstparm} compares the source burst properties with a sample of CVs, comprising donor flare, dwarf novae, micronovae, and magnetic-gating bursts, adapted from \cite{Ilkiewicz24} and updated to include the recently studied IPs, PBC J0801.2-4625 \citep{Irving24}, DW Cnc \citep{Veresvarska25}, V515 And \citep{Rao26}, and IGR J17014-4306 \citep{Oliveira26}. The observed burst duration excludes a dwarf-nova classification, as burst durations in the comparison sample of dwarf novae range from 2.8 to 7.7 d. Similarly, a donor-flare classification is disfavored, as donor flares have much shorter durations. The estimated peak luminosity, total energy, and duration of PB 6108 are likely consistent with the magnetic-gating population, and are inconsistent with a micronova classification by 2-4 orders of magnitude in energy.

While the short, low-amplitude \textit{TESS} burst seems consistent with magnetically gated accretion, the long-term light curve of PB 6108 reveals a markedly different mode of variability. The source remained photometrically steady for approximately 16 yr, aside from the short-duration, low-amplitude burst captured by \textit {TESS}. Subsequently, several outburst episodes occurred, with durations of $\sim$ 10 d and $\sim$ 20 d and amplitudes of $\sim$ 2.5 mag and $\sim$ 1.5 mag, respectively. These timescales and amplitudes are more typical of dwarf-nova outbursts.  The coexistence of both phenomena in a single system is not unprecedented.  An IP, V1062 \~Tau, was previously known only for short ($\sim$ few hours), weak ($<$ 1 mag) mass-transfer-type brightening event \citep{Lipkin04}. A subsequent search of the $\sim$19 yr AAVSO archive later revealed a longer ($\sim$ 1 week), higher-amplitude event consistent with a dwarf nova outburst \citep{Hameury22}. Similarly, the short-burst sequence in V1223 Sgr emerged as the system recovered from its 2018-2019 low state \citep{Covington22}, suggesting the change in outburst behavior was driven by an evolving mass-transfer rate \citep{Hameury22}. Other IPs, such as YY Dra and XY Ari also show normal and longer outbursts well reproduced by the DIM \citep{Hameury17}, and GK Per remains a well-established example of disc-instability-driven outbursts in an IP \citep{Kim92, Simon02}. This dual behavior observed in IPs may therefore be expected rather than anomalous. Whether a given IP displays short bursts, dwarf-nova outbursts, or remains stable likely depends on where the mass-transfer rate from the secondary sits relative to the critical thresholds for the thermal-viscous and magnetic-gating instabilities \citep[see][]{Hameury17, Hameury22}. As a result, a single system may occupy different instability regimes at different epochs as its mass-transfer rate evolves. The behavior observed in PB 6108 may tentatively reflect such a secular drift in the mass-transfer rate from the donor, driving the disc between the magnetically gated and DIM-unstable regimes.

 The location of PB 6108, along with other confirmed IPs from Mukai's catalog\footnote{\url{https://asd.gsfc.nasa.gov/Koji.Mukai/iphome/iphome.html}} including CTCV J0333-4451 \citep{Ilkiewicz24} and PBC J0801.2-4625 \citep{Irving24}, is shown in Figure \ref{fig:dist_IPs}. PB 6108 has a relatively high spin-to-orbital ($P_\omega$/$P_\Omega$) period ratio of $\sim$ 0.32 and lies just above the upper edge of the period gap, whereas the majority of the confirmed IP population shows $P_\omega$/$P_\Omega$ ratios in the range of $\sim$ 0.01$-$0.1. This makes PB 6108 a new addition to the limited population of IPs in this region, as very few (if any) confirmed IPs are found here (see Figure \ref{fig:dist_IPs}). Its spin-to-orbital period ratio closely matches that of EX Hya, V1025 Cen, and CTCV J0333-4451, whose variability has also been attributed to magnetic-gating bursts \citep{Mhlahlo07, Littlefield22, Ilkiewicz24}. This suggests that magnetic gating may be a common phenomenon among IPs with high spin-to-orbital period ratios. A notable exception is V1223 Sgr, a conventional IP with a relatively lower ratio of $\sim$ 0.06, in which magnetic gating bursts have also been detected \citep{Hameury22}. These magnetic-gating IPs are highlighted with cyan triangles in Figure \ref{fig:dist_IPs}.


\section{Conclusions}\label{sec:conc}
This work presents the first detailed characteristics of the CV PB~6108 based on high-cadence, long-baseline \textit {TESS} photometry, leading to the following conclusions:

\begin{enumerate}
    \item The presence of coherent periodicities in PB~6108, including an orbital period of $\sim$ 3.1 h, a spin period of $\sim$ 3524 s, a beat period of $\sim$ 5140 s, and harmonics of the spin and orbital frequencies, provides evidence that the system belongs to the IP class of magnetic CVs, where the presence of the beat signal suggests reprocessing of the spin-modulated emission at the stream-disc impact region or on the secondary star.
    With a relatively high spin-to-orbital period ratio of $\sim$0.32 and an orbital period just above the upper edge of the period gap, PB~6108 adds a new example to the limited population of IPs in this region of parameter space.
    \item The \textit {TESS} light curve reveals a short burst feature during the  quiescent-phase interval, with a duration of $\sim$ 0.3~d, a  peak luminosity of  $\sim$  1.4$\times10^{32}$~erg~s$^{-1}$, and a total energy of $\sim$ 5.4$\times10^{35}$~erg. Its short duration excludes a dwarf-nova origin, and the total energy is 2$-$4 orders of magnitude lower than typical 
     micronova events, disfavoring that interpretation as well. Instead, the estimated burst parameters are  consistent with a magnetic-gating origin. In contrast, following the $\sim$ 16~yr interval of photometric quiescence, the long-term light curve shows that PB 6108 subsequently underwent outbursts 
     of longer duration ($\sim$ 10$-$20 d) and higher amplitude ($\sim$ 1.5$-$2.5 mag), consistent with disc-instability dwarf-nova behavior. This suggests that PB 6108 may have transitioned into the DIM-unstable regime after an extended interval, suggesting a secular variation in the mass-transfer rate from the donor.
\end{enumerate}



\section*{Acknowledgments}

I thank the anonymous referee for providing useful comments and suggestions that improved the manuscript considerably. AJ acknowledges support from the Centro de Astrofisica y Tecnologias Afines (CATA) fellowship via grant Agencia Nacional de Investigacion y Desarrollo (ANID), BASAL FB210003. This paper includes data collected with the \textit {TESS} mission, obtained from the MAST data archive at the Space Telescope Science Institute (STScI). Funding for the \textit {TESS} mission is provided by the NASA Explorer Program. This research is also based on observations obtained with the Samuel Oschin 48 inch telescope at the Palomar Observatory as part of the Zwicky Transient Facility project. ZTF is supported by the National Science Foundation under grant No. AST-1440341 and a collaboration including Caltech, IPAC, the Weizmann Institute for Science, the Oskar Klein Center at Stockholm University, the University of Maryland, the University of Washington, Deutsches Elektronen-Synchrotron and Humboldt University, Los Alamos National Laboratories, the TANGO Consortium of Taiwan, the University of Wisconsin at Milwaukee, and Lawrence Berkeley National Laboratories. Operations are conducted by the COO, IPAC, and UW. The CRTS survey is supported by the U.S. National Science Foundation under grants AST-0909182 and AST-1313422. ASAS-SN is supported by the Gordon and Betty Moore Foundation through grant GBMF5490 to the Ohio State University and NSF grant AST-1515927. Development of ASAS-SN has been supported by NSF grant AST-0908816, the Mt. Cuba Astronomical Foundation, the Center for Cosmology and AstroParticle Physics at the Ohio State University, the Chinese Academy of Sciences South America Center for Astronomy, the Villum Foundation, and George Skestos.


\bibliographystyle{mnras}
\bibliography{ref.bib}

\end{document}